\documentclass[11pt,a4paper]{article}
\ifdefined\AnonymousSubmission
  \usepackage[margin=26mm]{geometry}
\else
  \usepackage[hmargin=32mm,vmargin=35mm]{geometry}
\fi
\usepackage{amsmath,amssymb,amsthm,microtype}
\usepackage{authblk}
\usepackage[hidelinks]{hyperref}
\newcommand{\papertitle}{A Uniform 3-Approximation for Locally Greedy Superstrings}
\newcommand*{\byline}{Maksim Nikolaev}
\ifdefined\AnonymousSubmission
  \renewcommand{\byline}{}
\fi
\hypersetup{pdftitle={\papertitle},pdfauthor={\byline},
 pdfkeywords={shortest common superstring, greedy algorithm, uniform approximation}}
\newtheorem{theorem}{Theorem}
\newtheorem{lemma}[theorem]{Lemma}
\newtheorem{corollary}[theorem]{Corollary}
\newtheorem{proposition}[theorem]{Proposition}
\newcommand{\ov}{\operatorname{ov}}
\newcommand{\inn}{\operatorname{in}}
\newcommand{\out}{\operatorname{out}}
\newcommand{\opt}{\mathrm{OPT}}
\newcommand{\optcc}{\mathrm{OPTCC}}
\newcommand{\F}{\mathcal F}
\newcommand{\LeftChain}{\mathcal C_{\leftarrow}}
\newcommand{\RightChain}{\mathcal C_{\rightarrow}}
\newcommand{\LL}{\mathcal L}
\newcommand{\RR}{\mathcal R}
\newcommand{\w}[1]{\mathtt{#1}}
\newcommand{\eps}{\varepsilon}
\title{A Uniform 3-Approximation\\for Locally Greedy Superstrings}
\author[1,2]{\byline\thanks{makc-nicko@yandex.ru}}
\affil[1]{Steklov Institute of Mathematics at Saint Petersburg, Russian Academy of Sciences}
\affil[2]{Markov Lab, Saint Petersburg State University}
\date{}
\begin{document}
\ifdefined\AnonymousSubmission
  \hypersetup{pageanchor=false}
  \begin{titlepage}
  \vspace*{.14\textheight}
  \begin{center}\LARGE A Uniform 3-Approximation\\for Locally Greedy Superstrings\par\end{center}
  \vspace{2em}
\else
  \maketitle
  \ifx\byline\empty\vspace{-2.25em}\fi
\fi
\begin{abstract}
The greedy algorithm for shortest common superstring was recently
shown to be a 3-approximation. We give an elementary proof that
local greediness suffices for the same bound. A merge is locally
greedy if changing either of its two strings alone cannot increase
the overlap.

Our main result compares the locally greedy superstring with any
word containing at least three occurrences of each input string. Choose
three distinct occurrences of each input, allowing overlaps.
An occurrence of a string is induced if it lies entirely within
some placed input. For every nonempty pattern, the chosen copies
induce at least as many occurrences as the locally greedy superstring.
It follows, in particular, that this superstring has length at most
$\opt+2\optcc\le 3\opt$, where $\opt$ is the length of a shortest
common superstring and $\optcc$ is the minimum cost of a cycle
cover.
\end{abstract}
\ifdefined\AnonymousSubmission
  \end{titlepage}
  \hypersetup{pageanchor=true}
\fi

\section{Introduction}

The shortest common superstring problem asks for a shortest word
containing all strings in a given set as substrings. We assume
throughout that no input is a substring of another. The greedy
algorithm (GA) repeatedly chooses an ordered pair of distinct
current strings with maximum suffix--prefix overlap and
merges them along that overlap. Tarhio and Ukkonen~\cite{tu}
conjectured in 1988 that the resulting word is at most twice as
long as a shortest superstring.

Recent work has placed the worst-case approximation ratio of GA
between $2.4$ and $3$. Shibata~\cite{shibata} disproved the conjecture
with a lower bound of $9/4$, subsequently improved to $12/5$ by Chukhin
et al.~\cite{joint}. On the upper-bound side, a cycle-cover
inequality of Chukhin, Kulikov, Mihajlin and Smal~\cite{joint,ckms}
brought the bound down from $(\sqrt{67}+2)/3$ due to Englert,
Matsakis and Vesel\'y~\cite{emv} to~$3$. The step from the cycle-cover
inequality to the bound for GA uses the nonincreasing order of
overlap lengths in the analysis of Blum et al.~\cite[Section~5]{blum}.

We show that \emph{local} greediness suffices for the factor
of three. The locally greedy algorithm (LGA), introduced by
Nikolaev~\cite{nikolaev}, may merge $x$ with $y$ whenever no longer
overlap is available out of $x$ or into $y$. Every run of GA is
locally greedy. LGA may take a short overlap even when a much
longer one is available elsewhere. The factor of three is tight
for LGA by the construction in~\cite[Section~4.1]{nikolaev}.

\paragraph{A uniform bound.}
Our proof counts occurrences directly. For a letter $a$, compare
the number of copies of $a$ in the output with the fewest possible
in any superstring. For instance, the two shortest superstrings
$\w{aba}$ and $\w{bab}$ of $\w{ab}$ and $\w{ba}$ minimize different
letter counts. A \emph{uniform} guarantee compares a single output
with all these minima simultaneously. Nikolaev~\cite[Section~1.1 and
Theorem~1]{nikolaev} stated a uniform factor of four for the
letter counts of LGA and suggested that a uniform factor of
three could yield the corresponding length bound for GA.

For a longer pattern, a merge can create a new occurrence across
a join. We count an occurrence if its entire interval lies in
at least one of the inputs placed by the algorithm. We count
it once even if several inputs cover it. For letters every
occurrence in the output is counted. Nikolaev's dissertation
introduces this notion of an \emph{induced occurrence} and states
a factor-four bound for it~\cite[Section~1.3 and Theorem~4]{thesis}.

Our main result compares a single locally greedy run with any
word in which every input occurs at least three times. Choose
three distinct placements of each input in this word. They may
overlap, even when they are copies of the same input. For every
nonempty substring of an input, these placements induce strictly
more occurrences than the locally greedy run.

Taking three separate copies of a competing superstring gives
the uniform bound. If a placement of the inputs in that
superstring induces $r$ occurrences of a nonempty substring of
an input, the locally greedy run induces at most $3r-1$.
Summing over the letters gives the factor of three for length.

\paragraph{A bound in terms of a cycle cover.}
The freedom to overlap the three copies gives a stronger length
bound. Starting with a shortest superstring, we can add two more
copies of every input by traversing each cycle of a minimum-cost
cycle cover twice. Each traversal adds just the cost of that cycle
to the length. Thus, if $A$ is the input order produced by a
locally greedy run, its output $w_A$ satisfies
\[
                  |w_A|\le \opt+2\optcc\le 3\opt,
\]
where $\opt$ is the shortest superstring length and $\optcc$ is
the minimum cycle-cover cost. For GA, this length bound can
also be obtained by combining the cycle-cover analysis of
Blum et al.~\cite[Section~5]{blum} with the inequality of
Chukhin et al.~\cite[Theorem~3.1]{joint}. Here it follows for
every locally greedy run from the comparison of induced occurrences.

For example, the two strings
$(\w{ab})^k$ and $(\w{ba})^k$ overlap in $2k-1$ letters in either
direction. Thus $\opt=2k+1$ and $\optcc=2$, so the bound is
within four letters of the optimum for every $k\ge1$.

\paragraph{Proof idea.}
Each merge joins two blocks of inputs. Once two inputs belong
to the same block they stay together, so any two blocks are nested
or disjoint. Following Blum et al.~\cite{blum}, we show that a
potential join improving both its ends in the final order must
point from the last input of some block back to its first.

Suppose a pattern occurs at most once in each input. For each
induced occurrence in the greedy output we choose one input
covering it. We can choose these representatives and color them
red or blue so that two of the same color can never share their
occurrence. In the comparison word each member of the larger
color class contributes three occurrences, all with distinct
starts across the whole class.

For a pattern that repeats within an input, we argue by induction
from longer patterns to shorter ones. Group its induced occurrences
by the next letter, provided that some placed input covers both
the occurrence and that letter. Each group now corresponds to a
longer pattern. An occurrence that ends at the boundary of every
input covering it belongs to no group. We can also group by the
preceding letter, with a similar difficulty at left boundaries.

Suppose that in the comparison word every induced occurrence
extends by the same letter. We then face the same counting problem
for a longer pattern. We keep extending as long as this happens
and the longer pattern still repeats within an input. The key
lemma lets us choose a direction, left or right, in which at most
one greedy occurrence is lost at a boundary over the entire chain,
including its last pattern.

Our goal is a difference of one in favor of the comparison word.
To allow for a possible boundary loss, we need a difference of
two at the end of the chain. Two distinct extension letters give
one each by induction. With a single letter, the extra unit comes
from a drop in the comparison count or from the stronger bound
for a pattern occurring at most once per input.

\section{Induced occurrences and main results}
\label{sec:statement}

\subsection{Strings and placements}

Let $S$ be a finite nonempty set of nonempty strings over a finite
alphabet $\Sigma$. We assume that no input is a substring of a
different input. Denote by $\F$ the set of nonempty substrings
(\emph{factors}) of members of $S$. We write $|w|$ for the length
of a word and $|w|_s$ for the number of starts of $s$ in $w$.
Occurrences may overlap. We number positions from zero.

A \emph{placement} of an input $u$ in a word $w$ is a choice of an
occurrence of $u$ in $w$. We identify it with its interval of
positions. Given a family $P$ of placements in $w$, an occurrence
of $s$ is \emph{induced} by $P$ if its interval is contained in at
least one member of $P$. Write $f_P(s)$ for the number of distinct
starts of such occurrences. In particular, if two placements overlap in
a copy of $s$, this copy counts once. Coverage by the union of
two placements alone does not suffice.

For nonempty words $u,v$, let $\ov(u,v)$ be the longest proper
suffix of $u$ that is a proper prefix of $v$, possibly the empty word
$\eps$. Put $o(u,v)=|\ov(u,v)|$. For $u=v$ this is the length of
the longest proper border. A \emph{match} from $u$ to $v$ is any
such suffix and prefix, with no maximality requirement. Merging
$u$ with $v$ identifies their copies of $\ov(u,v)$.

A nonempty list $Q=(u_1,\ldots,u_k)$ of inputs, possibly with
repetitions, spells a word $w_Q$. Start $u_1$ at zero and, for
$1\le i<k$, start $u_{i+1}$ exactly $|u_i|-o(u_i,u_{i+1})$
positions after the start of $u_i$. Each placement extends beyond
the previous one, so the word built so far always ends with the
most recently placed input. We write $f_Q(s)$ for the number of
occurrences induced by these placements. A \emph{join} is a pair
of consecutive entries in the list. Its length is the length of
their overlap. An \emph{order} is a list in which each input
occurs exactly once.

Both starts and ends of the placements increase strictly. Thus the
placements covering any given occurrence are consecutive, and
\begin{equation}\label{eq:count}
 f_Q(s)=\sum_{i=1}^{k}|u_i|_s
       -\sum_{i=1}^{k-1}|\ov(u_i,u_{i+1})|_s .
\end{equation}
Indeed, an occurrence covered by $j\ge 1$ placements contributes
$j$ to the first sum and $j-1$ to the second. This explains the
use of occurrence counts as overlap weights in~\cite[Section~3.2]{nikolaev}.

\paragraph{Dependence on the placements.}
The following two orders spell the same word
$\w{caabbedaabbf}$ (see also~\cite[Section~1.3]{thesis}).
\[
\begin{aligned}
 P&=(\w{caa},\w{aab},\w{bbe},\w{daa},\w{abb},\w{bbf}),\\
 Q&=(\w{caa},\w{aab},\w{abb},\w{bbe},\w{daa},\w{bbf}).
\end{aligned}
\]
In $P$, the inputs $\w{aab}$ and $\w{abb}$ cover different copies
of $\w{ab}$. In $Q$ they cover the same copy. The second copy now
straddles the join from $\w{daa}$ to $\w{bbf}$, so
$f_P(\w{ab})=2$ and $f_Q(\w{ab})=1$. For a single letter $a$ we
always have $f_Q(a)=|w_Q|_a$, since every position is covered.

\subsection{Greedy merging and the comparison theorem}

A step of LGA chooses distinct current words $x,y$ satisfying
\[
 o(x,y)\ge o(x,z)\quad(z\ne x),\qquad
 o(x,y)\ge o(z,y)\quad(z\ne y)
\]
for all current words $z$ in the indicated ranges. It replaces
$x,y$ by their merge and concatenates their lists of inputs.
Initially each list is a singleton. Merging continues until one
word remains. GA maximizes $o(x,y)$ over all
ordered pairs of distinct current words. All ties are arbitrary.
Let $A$ be the final order. Section~\ref{sec:interval} shows
that the run produces $w_A$ with precisely the placements
specified by $A$. Thus $f_A(s)$ counts the occurrences induced
by the run.

\begin{theorem}[Comparison with three placements]\label{th:main}
Let $A$ be the order produced by any run of LGA, including any
run of GA. In a word $w$, choose three distinct placements of
each input and let $B$ be the family of all chosen placements.
Then, simultaneously for every $s\in\F$,
\begin{equation}\label{eq:main}
                     f_A(s)+1\le f_B(s)\le |w|_s .
\end{equation}
\end{theorem}

The family $B$ may have arbitrary gaps and intersections. Even
the three copies of a single input may overlap, as do the copies
of $\w{aaa}$ at positions $0,1,2$ in $\w{aaaaa}$. For a nonempty
pattern outside $\F$ both induced counts are zero.

\begin{corollary}[Uniform approximation]\label{cor:uniform}
For every comparison order $Q$ and every $s\in\F$,
\begin{equation}\label{eq:uniform}
                          f_A(s)\le 3 f_Q(s)-1 .
\end{equation}
More generally, let $P$ place each input once in an arbitrary
superstring $w_0$. For every $s\in\F$, if $P$ induces $r$
occurrences of $s$, then $f_A(s)\le 3r-1$.
\end{corollary}
\begin{proof}
Take $w=w_0^3$ and let $B$ consist of the placements of $P$
repeated in each of the three copies of $w_0$. Every induced
occurrence lies within one copy, so $f_B(s)=3r$ exactly. Taking $w_0=w_Q$
gives~\eqref{eq:uniform}.
\end{proof}

For a fixed $s$, the minimum possible $r$ is the same whether we
allow arbitrary placements or only orders. To see this, sort the
placements in $w_0$ by start. Their ends increase strictly as well,
by noncontainment. Formula~\eqref{eq:count} holds with the actual
intersections of successive placements, using $\eps$ for disjoint
intervals. Each intersection is a suffix of the corresponding
maximum overlap, so replacing it by that overlap cannot increase
the induced count. This argument works for all factors at once.

\paragraph{Length and cycle covers.}
Write $\opt$ for the length of a shortest common superstring
and $\opt_3$ for the minimum length of a word containing at
least three occurrences of each input. The latter is a special
case of the shortest superstring problem with
multiplicities~\cite{cr,multi}. Only the comparison word has
to meet this requirement. LGA receives one copy of each input.

A cycle cover partitions the inputs into directed cycles. The
cost of an edge $u\to v$ is the shift $|u|-o(u,v)$, and the
cost of a cover is the sum of its edge costs. We allow loops,
using the longest proper border for $\ov(u,u)$. Let $\optcc$
denote the minimum cost of a cycle cover.

\begin{corollary}[Length]\label{cor:length}
Let $\Sigma_S$ be the set of letters used in the inputs. Then
\begin{equation}\label{eq:length}
 |w_A|+|\Sigma_S|\le \opt_3\le \opt+2\optcc\le 3\opt .
\end{equation}
\end{corollary}
\begin{proof}
Choose three placements per input in a word $w$ of length $\opt_3$
and sum~\eqref{eq:main} over $\Sigma_S$. Every position of $w_A$
is counted once, and at most $|w|$ positions are counted in $w$.
This gives the first inequality.

Fix an order spelling a shortest superstring. Such an order
exists by the sorting argument above, since maximizing the
successive overlaps cannot increase the length. The length of a
spelling is the sum of its shifts plus the length of its last input. Closing the order into a cycle
replaces that last length by a shift no larger than it, proving
$\optcc\le\opt$.

To bound $\opt_3$, fix a minimum-cost cover. For each cycle
$(u_1,\ldots,u_t)$, replace the entry $u_1$ in the order by
the list $(u_1,u_2,\ldots,u_t,u_1)$. Both ends are $u_1$,
so the joins to the rest of the list are unchanged. The new
shifts sum to the cost of the cycle. This adds one placement of each member of the
cycle, including in the case of a loop, where the replacement is
$u_1,u_1$. All shifts are positive, so repeated copies have
distinct starts. Inserting each cycle twice, each time at
the first copy of $u_1$, gives a word of length $\opt+2\optcc$
with three placements of every input.
\end{proof}

\paragraph{The threshold of three.}
With only two placements of each input, even the weaker inequality
$f_A(s)\le f_B(s)$ can fail. The example
in~\cite[Section~4.2]{nikolaev} gives a GA output with five copies
of $\w b$ and a superstring $w_0$ with only two. Placing the inputs
once in each half of $w=w_0^2$ gives $f_B(\w b)\le4<5=f_A(\w b)$.
Appendix~\ref{sec:sharp} gives separate examples attaining equality
in the first inequality of~\eqref{eq:main} and in~\eqref{eq:uniform}.

\section{Proof of the comparison theorem}\label{sec:proof}

Fix the final order $A$ of a locally greedy run and the family
$B$ of three placements per input in $w$. We first isolate the
property of $A$ used in the proof. We then prove a stronger
estimate for factors occurring at most once per input, which
we will use in the induction for the remaining factors.

\subsection{Intervals in the greedy order}\label{sec:interval}

Each merge of two current words creates a join in the final
order $A$, from the last input of the first list to the first
input of the second.

Write $u<v$ if $u$ precedes $v$ in $A$. Let $\out(u)$ and $\inn(u)$
be the lengths of the outgoing and incoming joins of $u$, using
zero for a missing neighbor. A pair $u\to v$ of distinct inputs is
a \emph{strict improvement} if
\begin{equation}\label{eq:strict}
                 o(u,v)>\max\{\out(u),\inn(v)\}.
\end{equation}
The following lemma adapts the noncrossing property of
Blum et al.~\cite[Lemma~13]{blum} and
Nikolaev~\cite[Observation~2]{nikolaev} to strict improvements.

\begin{lemma}[Interval property]\label{lem:interval}
The output of LGA is $w_A$ with its prescribed placements.
For every strict improvement $u\to v$ we have $v<u$. The closed
intervals $[v,u]$ arising this way are laminar, that is, any two
are disjoint or one contains the other.
\end{lemma}
\begin{proof}
We first verify that the current words remain substring-free.
Suppose the algorithm merges $x$ with $y$ and $z$ is a third
current word. By induction $z$ occurs in neither $x$ nor $y$.
An occurrence in the merge would therefore start before $y$ and
end after $x$. Its part inside $x$ would be a match from $x$ to
$z$ longer than $o(x,y)$. This match is proper since $z$ cannot
contain $x$. This contradicts local maximality. Conversely, $z$
cannot contain the merge, since then it would contain $x$.

Write $x'$ for the merge of $x$ with $y$. Every match from $x'$
to $z$ is shorter than $|y|$, since otherwise $z$ would contain $y$. As $x'$ ends in
$y$, this gives $o(x',z)=o(y,z)$. Likewise $o(z,x')=o(z,x)$.
Inductively the overlap between two current words is the overlap
between the last input of the first list and the first input of
the second. This proves the assertion about $w_A$.

Each current list forms a block in the final order. Blocks seen
at any two stages are disjoint or nested, since a merge only
concatenates lists. Consider a strict improvement $u\to v$ just
before the first merge that gives $u$ a successor or $v$ a
predecessor. At this time $u$ ends its block and $v$ starts its
block. If these blocks were different, their join would improve
the chosen merge at a common end, by~\eqref{eq:strict}. Hence they
are the same block, starting at $v$ and ending at $u$. If neither
event occurs, the final block itself has these endpoints.
\end{proof}

From here on we use only the interval property of $A$ and the
placements specified by that order. In particular, we will not
compare the times at which different joins were chosen.

Include all singleton intervals in the family of
Lemma~\ref{lem:interval}. We record a consequence that also
explains why the intervals are closed.

\begin{lemma}\label{lem:four}
If $u_1,u_2$ are distinct and $v_1,v_2$ are distinct, the family
cannot contain all four intervals $[u_i,v_j]$.
\end{lemma}
\begin{proof}
Order the endpoints so that $u_1<u_2$ and $v_1<v_2$.
Having all four intervals requires $u_2\le v_1$. Then $[u_1,v_1]$
and $[u_2,v_2]$ intersect without containment, even if $u_2=v_1$.
\end{proof}

\subsection{A factor occurring at most once per input}\label{sec:simple}

Call $s\in\F$ \emph{simple} if $|u|_s\le 1$ for every $u\in S$,
and \emph{repeated} otherwise. The cycle-cover comparisons of
Blum et al.~\cite[Section~5]{blum} and
Nikolaev~\cite[p.~45, (4.6)]{thesis} motivate the bound
$f_A(s)\le 2f_Q(s)$ for simple $s$ and any comparison order $Q$.
We prove it directly from the interval property, together with the
estimate for three placements needed in Section~\ref{sec:induction}.

Fix a simple $s$. An input or a match is \emph{marked} if it
contains $s$. A pair $u\to v$ is marked when $\ov(u,v)$ is marked.

A marked match from $u$ to $v$ aligns their unique copies of $s$.
In particular, if $d(u)$ denotes the start of $s$ within $u$ and
the match has length $\ell$, then
\begin{equation}\label{eq:offset}
                  d(u)-d(v)=|u|-\ell>0 .
\end{equation}
Thus marked pairs cannot form a directed cycle, and a marked
self-match is impossible. Also, any marked match is the maximum
overlap. A longer one would contain the marked suffix of $u$ and
would have to satisfy~\eqref{eq:offset} with the same offsets.

The marked inputs, joined by the marked consecutive pairs of $A$,
form disjoint chains, possibly singletons. Each chain corresponds
to one induced occurrence of $s$ in $w_A$. Indeed, each of its joins
aligns the two copies, and all placements covering a fixed copy
are consecutive. There are exactly $f_A(s)$ chains.

\begin{lemma}[Representatives]\label{lem:reps}
One can choose one input from each chain and color the chosen
inputs red or blue so that no two of the same color have a marked
match in either direction.
\end{lemma}

\begin{proof}
\emph{Coloring the chains.}
Every marked strict improvement goes from a later chain to an
earlier chain. It points backwards by Lemma~\ref{lem:interval},
and joining two members of the same chain backwards would give
a marked cycle.

In each chain, all sources of marked strict improvements precede
all targets of marked strict improvements. Otherwise some target
$v$ would precede or equal some source $u$ in that chain. There
would be marked strict improvements $u\to h$ and $t\to v$ with
$h<v\le u<t$. The intervals $[h,u]$ and $[v,t]$ would cross.

Color an initial segment of the chain red and the rest blue,
including every source in the red segment and every target in the
blue segment. Either segment may be empty. We have arranged that
\begin{enumerate}
\item every marked strict improvement goes from red to blue,
\item no marked join of $A$ goes from blue to red.
\end{enumerate}

\emph{Choosing the representatives.}
We keep two sets of marked inputs, $U$ for candidate sources
and $V$ for candidate targets. We maintain the invariant
\begin{equation}\label{eq:uv}
 \text{every marked pair from $U$ to $V$ goes from red to blue.}
\end{equation}
Thus a representative in $U\cap V$ can play either role.
Our goal is to make $U\cap V$ meet every chain.

Initially $U$ contains just the last input of each chain and $V$
just the first. For $x\in U$ the outgoing join is absent or
unmarked. Hence any marked match out of $x$ is longer than
$\out(x)$, since suffixes of $x$ are nested. The analogous
statement holds for incoming joins at $y\in V$. Thus any marked
pair from $U$ to $V$ is a strict improvement, proving
\eqref{eq:uv} initially.

Each chain of $k$ inputs starts with two memberships, one in
each set. We will add one membership per join of the chain.
This will give $k+1$ memberships among $k$ inputs, forcing some
input to belong to both sets.

Process the marked joins of
the final order $A$ in \emph{nondecreasing} order of overlap
length, breaking ties arbitrarily. This order of processing is
independent of the order of the merges. At a join $u\to v$
we will add either $u$ to $U$ or $v$ to $V$. At this point
$u\notin U$ and $v\notin V$, since this is the unique outgoing
join of $u$ and the unique incoming join of $v$.

Suppose that both choices violate~\eqref{eq:uv}. There must be
$x\in U$ and $y\in V$ such that
\[
             x\to v\quad\text{and}\quad u\to y
\]
are marked and neither goes from red to blue. Neither is a
strict improvement. We claim that both overlaps have length at
most $\ell=o(u,v)$. Indeed, if $o(x,v)>\ell=\inn(v)$, then
$\out(x)\ge o(x,v)$. The outgoing join of $x$ would be marked
and longer than $\ell$. But a member of $U$ with a marked
outgoing join could only have entered $U$ when that join was
processed. The order of processing rules this out. The same
argument at $y\in V$ gives $o(u,y)\le\ell$.

Now $\ov(x,v)$ is a prefix and $\ov(u,y)$ is a suffix of the word
$\ov(u,v)$. Both contain its unique occurrence of $s$.
Their intersection ends the prefix and begins the suffix, so it
is a marked match from $x$ to $y$. It is proper at both ends
because the original two matches were proper. In particular
$x\ne y$ by~\eqref{eq:offset}. This intersection is the string
argument behind the Monge inequality for overlaps~\cite{tu}.

By~\eqref{eq:uv}, $x$ is red and $y$ is blue. Since $x\to v$
does not go from red to blue, $v$ is red. The chain join
$u\to v$ then forces $u$ to be red, making $u\to y$ red to
blue after all. This contradiction proves that one of the two
additions is always possible.

As planned, every chain $C$ now satisfies
$|U\cap C|+|V\cap C|=|C|+1$. Choose one input from $U\cap V$
in each chain. By~\eqref{eq:uv}, any marked pair between chosen
inputs goes from red to blue, as required.
\end{proof}

\begin{corollary}\label{cor:simple}
Let $s$ be simple. For every comparison order $Q$ and every
family $B$ of three distinct placements per input,
\begin{equation}\label{eq:simple}
 f_Q(s)\ge \left\lceil\frac{f_A(s)}2\right\rceil,\qquad
 f_B(s)\ge 3\left\lceil\frac{f_A(s)}2\right\rceil .
\end{equation}
\end{corollary}
\begin{proof}
Take the larger color class in Lemma~\ref{lem:reps}. It contains
at least $\lceil f_A(s)/2\rceil$ representatives. In any
family of placements, two representatives of this color cannot
contribute the same start of $s$. Otherwise their
placements would intersect in a copy of $s$. Neither input
contains the other, so their intersection would give a marked
match.

Each representative contributes one start in $Q$ and three
distinct starts in $B$, since the offset of $s$ within the
representative is fixed. This proves both inequalities.
\end{proof}

\subsection{Occurrences at the boundaries of inputs}\label{sec:boundary}

From now on $s$ may be repeated. Set $f_A(t)=f_B(t)=0$ for nonempty
words $t\notin\F$. For $t\in\F$ put
\begin{equation}\label{eq:boundary}
 L(t)=f_A(t)-\sum_{a\in\Sigma}f_A(at),\qquad
 R(t)=f_A(t)-\sum_{b\in\Sigma}f_A(tb).
\end{equation}
Forgetting the last letter maps induced occurrences of all the
words $tb$ injectively to induced occurrences of $t$. Indeed, the
letter after a given occurrence, if present, is unique. Hence
$R(t)$ counts precisely the occurrences with no induced extension
to the right. The corresponding statement for $L(t)$ uses the map
that forgets the first letter, shifting the start by one.
In the comparison word the same maps give
\begin{equation}\label{eq:forget}
        \sum_{a\in\Sigma}f_B(at)\le f_B(t),\qquad
        \sum_{b\in\Sigma}f_B(tb)\le f_B(t).
\end{equation}

For the greedy order define
\[
\begin{aligned}
 \LL(t)&=\{u\in S:u\text{ begins with }t,\ \inn(u)<|t|\},\\
 \RR(t)&=\{v\in S:v\text{ ends with }t,\ \out(v)<|t|\}.
\end{aligned}
\]
These are exactly the inputs responsible for the two boundary
counts. More precisely,
\begin{equation}\label{eq:endpoints}
                  L(t)=|\LL(t)|,\qquad R(t)=|\RR(t)|.
\end{equation}
For the second identity, any induced occurrence of $t$ that
cannot extend to the right must end at the end of a covering
input $v$. Such an input is unique since the placement ends
increase strictly. If there is a next input, it covers this entire
suffix and extends beyond it precisely when $\out(v)\ge |t|$.
If $\out(v)<|t|$, every later input starts too far to the right,
and every earlier input ends before $v$ does. Thus the suffix
of each $v\in\RR(t)$ also gives an occurrence with no induced
right extension. This proves the second identity. The first
follows by reversing the words and their order.

\subsection{Forced extensions of a repeated factor}\label{sec:force}

Fix a repeated factor $s$. We follow extensions that are still
repeated and preserve all induced occurrences in the comparison.
Write $\LeftChain(s)$ and $\RightChain(s)$ for the resulting
chains of left and right extensions. Explicitly,
\[
\begin{aligned}
 \LeftChain(s)&=\{xs\in\F:f_B(xs)=f_B(s),\ xs\text{ is repeated}\},\\
 \RightChain(s)&=\{sy\in\F:f_B(sy)=f_B(s),\ sy\text{ is repeated}\}.
\end{aligned}
\]
Each chain contains $s$ itself. If $f_B(sy)=f_B(s)$, forgetting
$y$ gives a bijection from the induced occurrences of $sy$ to
those of $s$. Thus every $B$-induced occurrence of $s$ extends
to an induced copy of $sy$, possibly covered by a different
placement. In particular, after any copy of $s$ in any input,
the remaining letters agree with $y$ as far as both are defined.
To see this, use any one of the chosen placements of that input
in $w$.

All such extensions agree at any fixed induced start of $s$,
so $\RightChain(s)$ is a chain under the prefix relation.
No lengths are skipped. Every intermediate prefix from $s$ to
$sy$ has count $f_B(s)$ by~\eqref{eq:forget}, and is repeated
because $sy$ is repeated. Symmetrically, $\LeftChain(s)$ is
a chain under the suffix relation.

For example, take $S=\{\w{cabcab},\w{dca},\w{abe}\}$ and
$w=(\w{cabcabdcabe})^3$. Form $B$ by placing the three inputs
at offsets $0,6,8$, respectively, in each copy of $\w{cabcabdcabe}$.
Then
\[
 f_B(\w a)=f_B(\w{ca})=f_B(\w{ab})=9,\qquad f_B(\w{cab})=6.
\]
At position $8$ in the first copy, $\w{dca}$ supplies the left
extension of $\w a$ and $\w{abe}$ the right one. The word
$\w{cab}$ occurs at position $7$, but this occurrence is not
induced, since neither placement covers it. In the next proof
we need only that the combined word occurs \emph{somewhere} in
an input. Repetition will force this.

\begin{lemma}[Boundary bound]\label{lem:boundary}
For every repeated factor $s$,
\begin{equation}\label{eq:bound}
      \min\left\{\sum_{p\in\LeftChain(s)}L(p),\quad
                   \sum_{q\in\RightChain(s)}R(q)\right\}\le 1 .
\end{equation}
\end{lemma}

\begin{proof}
If both sums were at least two, we would obtain two distinct
left endpoints and two distinct right endpoints in $A$.
We will show that every pairing of a left and a right endpoint
gives either a strict improvement interval or a singleton.
The four intervals would contradict Lemma~\ref{lem:four}.

\emph{Distinct endpoints along a chain.}
For each $sy\in\RightChain(s)$, the word $sy$ itself contains
just one occurrence of $s$, even though $sy$ repeats in an input.
Otherwise extending the rightmost $B$-induced occurrence of $s$
to $sy$ would produce a still later induced occurrence of $s$. Consequently the sets
$\RR(q)$ for $q\in\RightChain(s)$ are pairwise disjoint. If two words in
this chain were suffixes of the same input, the shorter would be
a proper suffix of the longer, giving a second copy of $s$ in
the longer word. The symmetric argument using the leftmost
occurrence shows that the sets $\LL(p)$ for $p\in\LeftChain(s)$ are
pairwise disjoint.

\emph{Combining the two contexts.}
Take $xs\in\LeftChain(s)$ and $sy\in\RightChain(s)$, allowing
either context to be empty. We claim that $xsy$ is a factor of
some input. Since $xs$ is repeated, some input $z$
contains two copies of $xs$. Let $i<j$ be the starts of the
copies of $s$ at their ends. If fewer than $|sy|$ letters of
$z$ remained starting at $i$, the suffix of $z$ starting there
would be a prefix of $sy$, by the agreement proved above.
But that suffix contains both copies of $s$, which is impossible
in $sy$. Hence the full $y$ fits after the first copy, proving
the claim. This argument also covers overlapping copies of $xs$.

\emph{Pairing the endpoints.}
Every $u\in\LL(xs)$ begins with $xsy$. Indeed, it begins with $xs$
and must agree with the following $y$ for as long as it continues.
If it stopped earlier, it would be a proper prefix of $xsy$ and
thus a proper substring of $z$. This contradicts noncontainment.
By the left-hand agreement, every $v\in\RR(sy)$ ends with $xsy$.

For $u\ne v$, the match $xsy$ is proper at both ends by
noncontainment. Since $\out(v)<|sy|$ and $\inn(u)<|xs|$,
\[
 o(v,u)\ge |xsy|>\max\{\out(v),\inn(u)\}.
\]
Thus $[u,v]$ belongs to the interval family by
Lemma~\ref{lem:interval}. For $u=v$ it belongs by the singleton
convention.

Every member of $\bigcup_{p\in\LeftChain(s)}\LL(p)$ therefore
pairs with every member of $\bigcup_{q\in\RightChain(s)}\RR(q)$.
By Lemma~\ref{lem:four} one union has size at most one.
Disjointness and~\eqref{eq:endpoints} identify their sizes
with the two sums in~\eqref{eq:bound}.
\end{proof}

\subsection{Induction on factor length}\label{sec:induction}

\begin{proof}[Proof of Theorem~\ref{th:main}]
The upper bound $f_B(s)\le |w|_s$ holds by definition.
We prove $f_B(s)-f_A(s)\ge1$ in decreasing order of $|s|$.

For every $s\in\F$, one fixed offset in an input gives three
distinct starts of $s$ in $B$, one per placement. If $s$ is
repeated, take two offsets $i<j$ in one input with chosen
starts $k_1<k_2<k_3$. Even if the placements overlap, we
obtain four distinct induced starts of $s$,
\[
           k_1+i<k_2+i<k_3+i<k_3+j .
\]

If $s$ is simple, Corollary~\ref{cor:simple} gives
$3f_A(s)\le 2f_B(s)$. Since the counts are integers,
\begin{equation}\label{eq:extra}
             f_B(s)-f_A(s)\ge
                    \left\lceil\frac{f_B(s)}3\right\rceil .
\end{equation}
This proves the claim for simple factors, including all factors
of maximum length. We will use the stronger conclusion that the
difference is at least two whenever $f_B(s)\ge4$ and $s$ is simple.

Suppose now that $s$ is repeated. By Lemma~\ref{lem:boundary}
we may assume that the right boundary sum is at most one.
Otherwise use left extensions throughout. Let $t$ be the longest
word in $\RightChain(s)$. For every earlier member $q$ of this
chain, the next member $qb$ is its only one-letter right
extension in $\F$. Indeed, $f_B(qb)=f_B(q)$, so~\eqref{eq:forget}
leaves no induced occurrence for any other extension, and every
factor in $\F$ has positive count in $B$. Therefore
$f_A(q)=R(q)+f_A(qb)$. Summing these identities and using
\eqref{eq:boundary} at $t$ gives
\begin{equation}\label{eq:telescope}
        f_A(s)=\sum_{q\in\RightChain(s)}R(q)+\sum_b f_A(tb)
             \le 1+\sum_b f_A(tb).
\end{equation}
This also holds when $t=s$.

Recall that $f_B(t)=f_B(s)$. To allow for the possible boundary
loss in~\eqref{eq:telescope}, it suffices to show that
$\sum_b f_A(tb)\le f_B(t)-2$. At least one letter $b$ satisfies
$tb\in\F$, since the earlier of two occurrences of $t$ in one
input has a letter following it.

\emph{At least two extensions.}
If $tb\in\F$ for at least two letters $b$, the induction
hypothesis gives a difference of at least one for each such
letter. By~\eqref{eq:forget},
\[
          \sum_b f_A(tb)\le\sum_b f_B(tb)-2\le f_B(t)-2 .
\]

\emph{One extension with a smaller count.}
If there is just one such letter $b$ and $f_B(tb)<f_B(t)$, the
strict decrease gives one unit and induction gives the other.
Thus $f_A(tb)\le f_B(tb)-1\le f_B(t)-2$.

\emph{One extension with the same count.}
If $f_B(tb)=f_B(t)$, the extension $tb$ must be simple.
Otherwise it would be a member of $\RightChain(s)$ longer than
$t$. Since $s$ is repeated, $f_B(tb)=f_B(s)\ge4$.
Now~\eqref{eq:extra} gives $f_A(tb)\le f_B(tb)-2=f_B(t)-2$.

In every case~\eqref{eq:telescope} yields
$f_A(s)\le 1+f_B(t)-2=f_B(s)-1$.
\end{proof}

\ifdefined\AnonymousSubmission\clearpage\fi
\section*{AI methodology}
OpenAI's ChatGPT and Codex were used to develop the proofs,
including the choice of representatives, the argument for combining
left and right extensions, and the induction on factor length.
They also assisted in finding examples, writing and running
enumeration programs to test candidate statements on small instances,
checking the arguments for counterexamples, locating related work
and drafting the manuscript. The proofs are independent of the
computational checks.

\ifdefined\AnonymousSubmission\else\clearpage\fi

\ifdefined\AnonymousSubmission\clearpage\fi
\appendix
\section{Equality in the occurrence bounds}\label{sec:sharp}

\subsection{The additive term for overlapping placements}

Theorem~\ref{th:main} immediately extends to larger multiplicities.
Let $B$ consist of $m\ge3$ distinct placements of each input in
a word $w$. Retain the first three placements of each input in
order of start, obtaining $B_3$. For $s\in\F$, take the rightmost
$B_3$-induced occurrence of $s$ and a retained placement of an
input $u$ covering it. The same offset in the $m-3$ discarded
placements of $u$ gives $m-3$ distinct starts farther to the right.
Thus
\[
        f_B(s)\ge f_{B_3}(s)+m-3\ge f_A(s)+m-2 .
\]
Equality is possible even for GA. For $k\ge1$, the inputs
$(\w{ab})^k$ and $(\w{ba})^k$ overlap in $2k-1$ letters in either
direction, so GA may produce $w_A=(\w{ba})^k\w b$.
In $w=(\w{ab})^{m+k-1}\w a$, place the two inputs at the even
and odd positions, respectively, among the first $2m$ positions.
Every letter is covered, so $f_A(\w b)=k+1$ and
$f_B(\w b)=m+k-1$. For $m=3$ this attains the lower bound
in~\eqref{eq:main} for every $f_B(\w b)\ge3$.

\ifdefined\AnonymousSubmission\else\clearpage\fi
\subsection{The exact uniform bound for LGA}\label{sec:local}

\begin{proposition}\label{prop:exact}
For each integer $r\ge1$ there is a set of equal-length binary
strings for which the minimum number of copies of $\w b$ in any
superstring is $r$, and some LGA run uses $3r-1$ copies. The
supremum of the length ratio of LGA is three.
\end{proposition}

\begin{proof}
For $r=1$ the inputs $\w{ba}$ and $\w{ab}$ give $\w{bab}$ or
$\w{aba}$. For $r\ge2$ take the five length-$2r$ windows of
$w_0=\w{aaa}(\w{ba})^{r-1}\w{baa}$. In order of appearance they are
\[
\begin{aligned}
 u_1&=\w{aaa}(\w{ba})^{r-2}\w b,&
 u_2&=\w{aa}(\w{ba})^{r-1},\\
 u_3&=(\w{ab})^r,&
 u_4&=(\w{ba})^r,\\
 u_5&=\w a(\w{ba})^{r-2}\w{baa}.
\end{aligned}
\]
Their initial and final runs of $\w a$ distinguish them. Successive
windows overlap in $2r-1$ letters, so the order $(u_1,\ldots,u_5)$
spells $w_0$. Five distinct windows of length $2r$ need five starts,
which proves that $|w_0|=2r+4$ is optimal. The $r$ copies of $\w b$
in $w_0$ are also necessary because $u_4$ contains that many.

First choose $u_5\to u_1$ with overlap $\w{aa}$. For a longer match
out of $u_5$, a proper prefix of another input of length at least
three must end in $\w{aa}$. The only such prefix is $\w{aaa}$ of
$u_1$, whereas $u_5$ ends in $\w{baa}$. A longer match into $u_1$ would
require another input containing $\w{aaa}$. Thus the choice is
locally greedy.

Next choose $u_4\to u_3$, then prepend $u_2$ to the block
$(u_5,u_1)$.
Both overlaps have length $2r-1$, the largest possible between
distinct inputs. Indeed, deleting the first letter of $u_4$ gives
a prefix of $u_3$, and deleting the first letter of $u_2$ gives a
prefix of $u_5$. With two blocks left, either orientation is
locally greedy. Choose $A=(u_4,u_3,u_2,u_5,u_1)$. The final
join $u_3\to u_2$ has length zero because $u_3$ ends in $\w b$
and contains no $\w{aa}$.

Each of $u_3$ and $u_4$ contains $r$ copies of $\w b$, and each of the
other three inputs contains $r-1$. Each long overlap identifies
$r-1$ copies, and the remaining joins identify none. Thus
\[
 |w_A|_{\w b}=2r+3(r-1)-2(r-1)=3r-1,\qquad
 |w_A|=10r-2-2(2r-1)=6r .
\]
The ratio $6r/(2r+4)$ tends to three, matching
Corollary~\ref{cor:length}. For $r\ge2$ the first overlap has
length $2<2r-1$, so GA cannot make this choice.
\end{proof}

\end{document}